\documentclass[journal]{IEEEtran}

\usepackage[utf8]{inputenc}
\usepackage[T1]{fontenc}
\usepackage{amsmath,amssymb,amsfonts,amstext,amsthm}
\newtheorem{remark}{Remark}
\usepackage{bm}
\usepackage{graphicx}
\usepackage{booktabs}
\usepackage{multirow}
\usepackage{tabularx}
\usepackage{bigdelim}
\usepackage{pifont}
\usepackage{cancel}
\usepackage{xcolor}
\usepackage{pgfplots}
\pgfplotsset{compat=1.18}
\usepackage{cite}
\usepackage{hyperref}
\hypersetup{hidelinks}
\DeclareGraphicsExtensions{.pdf,.png,.jpg,.jpeg,.eps}

\newcommand{\bsx}{{\boldsymbol x}}
\newcommand{\bsy}{{\boldsymbol y}}
\newcommand{\bsX}{{\boldsymbol X}}
\newcommand{\bsM}{{\boldsymbol M}}
\newcommand{\bsz}{{\boldsymbol z}}
\newcommand{\bsbeta}{{\boldsymbol\beta}}
\newcommand{\bsm}{{\boldsymbol m}}
\newcommand{\bsmu}{{\boldsymbol\mu}}

\newcommand{\bstheta}{{\boldsymbol\theta}}
\newcommand{\bspsi}{{\boldsymbol\psi}}
\newcommand{\bsSigma}{{\boldsymbol\Sigma}}

\DeclareMathOperator*{\argmax}{arg\,max}

\title{Robust Inference Under Generalized Linear Models with Missing Gaussian Mixture Covariates: Application to Logistic Regression}
\author{Mohamed~Cherifi, Mohammed Nabil~El~Korso, Ammar~Mesloub, and Laurent~Ferro-Famil%
\thanks{M. Cherifi and A. Mesloub are with the Ecole Militaire Polytechnique, Bordj El Bahri, 16111 Algiers, Algeria (e-mail: mohamed.cherifi@emp.edu.dz; ammar.mesloub@emp.edu.dz).}%
\thanks{M. N. El Korso is with Universite Paris-Saclay, L2S, CNRS, 3 rue Joliot Curie, 91192 Gif-sur-Yvette, France (e-mail: mohammed-nabil.elkorso@l2s.centralesupelec.fr).}%
\thanks{L. Ferro-Famil is with ISAE-SUPAERO, 10 Av. Edouard Belin, 31400 Toulouse, France (e-mail: laurent.famil@isae-supaero.fr).}}

\begin{document}
\maketitle

\begin{abstract}
This paper explores inference techniques within the framework of generalized linear models, where covariates are subject to missing data and outliers and are modeled as a Gaussian mixture. The study extends traditional methodologies for handling missing data by incorporating the structure of Gaussian mixture covariates. Specifically, we propose a robust stochastic Expectation-Maximization algorithm tailored for logistic regression (SEM-GMM), which enhances the model's resilience to both missing values and outliers. Through extensive simulations, we assess the performance of our approach in the logistic-regression setting across various missing data scenarios and model specifications. The derivations are presented for a generic canonical-link GLM, and the algorithm extends to other canonical links with a straightforward IRLS update of the regression coefficients. The results demonstrate the robustness and effectiveness of our approach in estimating model parameters and producing accurate statistical inferences. Throughout the paper, the missing-data mechanism is assumed ignorable, i.e., MCAR or MAR; the MNAR setting, which would require an explicit model of the missingness process, is left for future work.
\end{abstract}


\section{Introduction}
In the context of statistical modeling, the Generalized Linear Model (GLM) serves as a fundamental framework for understanding and analyzing relationships between variables in diverse fields ranging from signal processing to epidemiology \cite{JN21,HEBG22,MWZ18}. With their versatility in handling various types of data and accommodating non-normal distributions, GLMs have become indispensable tools for inference and prediction. However, the presence of missing data within covariates, particularly when they follow a Gaussian Mixture Model (GMM), poses significant challenges to traditional GLM methodologies \cite{BF20}.

Missing data can occur under different mechanisms, such as Missing Completely at Random (MCAR), Missing at Random (MAR), or Missing Not at Random (MNAR) \cite{LR19,hippert2025missing,cherifi2025maximum}. In this paper, we focus on the case where missing data mechanism is considered ignorable, that is, they are assumed to follow an MCAR or MAR mechanism. This assumption allows us to mitigate potential biases in parameter estimation and to apply robust inference techniques.
The MNAR case, in which the missingness depends on the unobserved
values themselves and therefore requires an explicit model of the
missingness process, is outside the scope of this work and is discussed
as a direction for future research in the Conclusion.
The phenomenon of missing data is ubiquitous in real-world datasets and can stem from various sources such as experimental limitations, non-response, or data collection errors \cite{LR19}. Ignoring missingness or resorting to ad-hoc methods for handling it may lead to biased parameter estimates and inflated uncertainty, ultimately compromising the validity and reliability of statistical inferences \cite{LT20,HEBG21}. In recent years, considerable attention has been devoted to developing methodologies that address missing data mechanisms within the GLM framework \cite{ICLH05,ZS17}. However, much of this research has focused on scenarios where the covariates follow a Gaussian distribution \cite{LR19,BIM17}. In contrast, missing covariates following a Gaussian mixture model present a more complex and less explored challenge\cite{delmas2024elliptically}.

In addition to missing data, outliers often contaminate the covariates, further complicating the estimation process. Modeling the covariates using a mixture distribution not only allows for a more realistic representation of heterogeneous data, but also facilitates the separation of distinct data subspaces within a common environment, thereby enabling robust estimation of the missing covariate values. To obtain robust estimates in the presence of both missing data and outliers, it is crucial to reduce the influence of extreme observations\cite{cherifi2025robust}. A common strategy in robust statistics is to introduce a weighting function that downweights the influence of outliers in the estimation of parameters of interest. The purpose of this function is to mitigate the impact of outliers and enhance the robustness of the parameter estimates. In their work, Carroll and Pederson \cite{carroll1993robustness} demonstrated the effectiveness of such an approach in logistic regression models.

This article aims to fill this critical gap by proposing a comprehensive framework for inference under GLMs with missing covariates following a Gaussian mixture model. Our key contributions include: (i) The development of a flexible model that accounts for the complexities arising from both missing data and contaminated covariates; (ii) the introduction of robust estimation methods, including a weighting function to mitigate the influence of outliers; and (iii) Extensive simulation studies on both synthetic and real datasets have demonstrated the superiority of our approach over existing methodologies.

The paper is organized as follows. In Section II, we present the parametric data model and the inference problem. In Section III, we detail the derivation and analysis of an EM-based algorithm. For the E-step, owing to the absence of a closed-form solution, we rely on an approximation using a stochastic variant of the EM algorithm. Section IV presents numerical analyses to assess the usefulness of the proposed algorithm, and Section V concludes the paper.
\subsection{Related work and positioning}
\label{subsec:related}
Table~\ref{tab:positioning} summarizes how the proposed SEM-GMM differs from the closest existing approaches.
Likelihood-based methods for logistic regression with missing covariates, such as the SAEM algorithm of~\cite{JLJ20}, model the covariates with a single Gaussian distribution and are therefore sensitive to outliers. Robust logistic regression estimators~\cite{Pregibon82,BY96,carroll1993robustness} limit the influence of atypical observations but do not model the missingness mechanism, so that a prior imputation step is required. Multiple-imputation strategies (MICE-Rob~\cite{van2011mice} and Multiple~EM) impute and fit the regression separately, which is computationally more demanding (Table~\ref{tab:runtime}).
The closest work is our previous paper~\cite{cherifi2025robust}, which addresses the same problem (logistic regression with incomplete and contaminated covariates) with a single heavy-tailed Student-$t$ model for the covariates, estimated by a robust SAEM procedure. There, robustness comes from the heavy tails of one unimodal distribution. In the present paper, the covariates follow a Gaussian mixture: gross outliers, as well as possible subpopulations, are described by dedicated components with their own mean and covariance, and the missing entries of an observation are drawn mainly from the component it most likely belongs to (Section~III). The regression step is further robustified by the weighting function $W(\cdot)$ in~\eqref{R_beta}. In addition, the derivation is written for a generic canonical-link GLM (Remark~\ref{rem:generality}), whereas~\cite{cherifi2025robust} is specific to logistic regression.
We do not claim that the Gaussian mixture dominates the Student-$t$ model in all situations. The latter is more parsimonious and is well suited to mild, heavy-tailed contamination. The Gaussian mixture is preferable when the contamination is clustered, i.e., gross outliers form a group far from the bulk, or when the inliers are themselves heterogeneous, a situation that a single unimodal elliptical distribution cannot represent. Both regimes are compared numerically in Section~IV, including a heavy-tailed scenario that favours~\cite{cherifi2025robust} (Section~\ref{subsec:heavytail}).
\begin{table*}[htbp]
\centering
\caption{Positioning of SEM-GMM with respect to existing approaches.}
\label{tab:positioning}
\begin{tabular}{p{2.8cm}p{2.7cm}p{2.5cm}p{3.2cm}p{2.7cm}p{2.3cm}}
\toprule
Method & Covariate model & Missing data & Source of robustness & Algorithm & Scope \\
\midrule
SEM~\cite{JLJ20} & Gaussian & MCAR/MAR (joint model) & None & Stochastic (approximation) EM & Logistic \\
Pregibon~\cite{Pregibon82}, BY~\cite{BY96}, Carroll--Pederson~\cite{carroll1993robustness} & None (complete data) & Not modelled (prior imputation) & Bounded or weighted score & M-estimation & Logistic \\
MICE-Rob~\cite{van2011mice}, Multiple~EM & Imputation model (MCD-based for Multiple~EM) & Imputation, then fit & Robust weights and MCD & Multiple imputation & Logistic \\
SAEM-$t$~\cite{cherifi2025robust} & Student-$t$ (unimodal) & MCAR/MAR & Heavy tails & Robust SAEM & Logistic \\
\textbf{SEM-GMM} (this paper) & Gaussian mixture & MCAR/MAR & Dedicated components and weight $W(\cdot)$ & Stochastic EM & Canonical-link GLM \\
\bottomrule
\end{tabular}
\end{table*}

\texttt{Notations: } The following notations are used through
the paper. Matrices and vectors are represented by bold
uppercase and bold lowercase letters, respectively. Vectors are
by default in column orientation.   $(.)^T$ and $\mathbb{I}_{.}$
 denote the transpose and the indicator function, respectively.
$\mathbb{E}_{y|x}\left\{ y \right\}$ represents the expectation of the random variable $y$ w.r.t. the probability density function
$p(y|x)$.
 Finally, $\mathcal{N}(\bsm,\bsSigma)$  denotes  a    
 Gaussian distribution with mean $\bsm$ and covariance matrix $\bsSigma$.

\section{Model setup and problem formulation}
\label{sec:model}
Let us consider, for the $i$-th observation, a random variable response $y_i\in \mathbb{R}$, with $i\in \left\{1, \dots, n\right\}$,  which admits as a probability density function (pdf),  the canonical exponential family \cite{TLC22}
\begin{equation}\label{GLM}
 p(y_i|\bsx_i,\bsbeta) =  \exp \left(\frac{y_i h(\bsx_i,\bsbeta) - b(h(\bsx_i,\bsbeta))}{\phi} + c(y_i,\phi)\right)
\end{equation}
in which the covariates $\bsx_i\in \mathbb{R}^p$ and the regression parameters are denoted by $\bsbeta\in \mathbb{R}^p$, whereas $b(.), c(.)$ are known function and $\phi$ denotes the dispersion parameter. From (\ref{GLM}) we can notice that the choice of $b(.)$ leads to a specific pdf, as Normal, binomial, Poisson or Gamma, to cite a few.
\\
In order to fully defined the generalized linear model \cite{MN89}, we need to specify the relation between the mean of the response conditioned to the  covariates as
\begin{equation}\label{link_g}
g(\mathbb{E}_{y_i|\bsx_i,\bsbeta}\left\{y_i\right\})=\bsx_i^T \bsbeta
\end{equation}
in which the link function,  $g(.)$, combines linear predictor with mean.
\\
Since, $\mathbb{E}_{y_i|\bsx_i}\left\{y_i \right\}=b(\delta_i)'$, we can notice that the function $h$, involved in (\ref{GLM}), reads $h=(g \circ b')^{-1}$.
\\
In the following we assume that $g(.)$ is a canonical function, leading to $h(.)$ to be identity function, meaning that $ h(\bsx_i^T \bsbeta)=\bsx_i^T \bsbeta$. Consequently, (\ref{GLM}) reads
\begin{equation}\label{GLM_canonical_g}
p(y_i|\bsx_i) =  \exp\left(\frac{y_i \bsx_i^T \bsbeta + b(\bsx_i^T \bsbeta)}{\phi} + c(y_i,\phi)\right)
\end{equation}
As an example, the Gaussian, binomial, Poisson, Gamma and inverse-Gaussian pdfs can be expressed, respectively, by
$g_{\rm Gaussian}(\eta)=\eta$, $g_{\rm binomial}(\eta)=\ln\left( \frac{\eta}{1-\eta} \right)$, $g_{\rm Poisson}(\eta)=\ln \eta$, $g_{\rm Gamma}(\eta)=\frac{1}{\eta}$, $g_{\rm inverseGaussian}(\eta)=\frac{1}{\eta^2}$.
\\
In addition, we assume that the covariates follow a GMM, with $m$ mixtures, with unknown location and covariance parameters,
\begin{equation}
p(\bsx_i |  \left\{\mathbf{\bsm}_j\right\}_j, \left\{{\bsSigma}_j\right\}_j ) = \sum_{j}^{m} \pi_j \mathcal{N}(\bsx_i | \mathbf{\bsm}_j, {\bsSigma}_j)
\end{equation}
 in which $\pi_j$ denotes the proportion associated with the $j$-th component of the mixture, with, $\sum_{j}^{m} \pi_j = 1$,  whereas $\bsm_j$ and $\bsSigma_j$ are, respectively, the mean and covariance matrix of the $j$-th component.
 \\
 Finally, we assume that some of covariates' values are missing.
 The mask matrix $\bsM$, follows a probability mass function $p(\bsM|\bspsi)$, such that
 $$
[\bsM]_{ij}=  \left\{
    \begin{array}{ll}
        1 & \mbox{if } [\bsx_i]_j \ \ \ {\rm is \ observed} \\
         {\rm NaN} & \mbox{if } [\bsx_i]_j \ \ \ {\rm is \ missing}
    \end{array}
\right.
 $$

\textbf{Missing-data mechanisms.} Let $\bm{\psi}$ denote the parameters of the missingness mechanism. The mechanism is MCAR if $p([\bm{M}]_{i,:}\mid y_i,\bm{x}_i,\bm{\psi})=p([\bm{M}]_{i,:}\mid\bm{\psi})$, MAR if $p([\bm{M}]_{i,:}\mid y_i,\bm{x}_i,\bm{\psi})=p([\bm{M}]_{i,:}\mid y_i,\bm{x}_i^{\rm obs},\bm{\psi})$, and MNAR otherwise, i.e., when it depends on $\bm{x}_i^{\rm miss}$. The proposed procedure is valid under MCAR or MAR, with $y_i$ fully observed and $\bm{\psi}$ distinct from $\bm{\theta}$: the likelihood then factorizes (Section~III) and $\bm{\theta}$ can be estimated without modelling the mask. Under MNAR this factorization fails and the estimator is in general biased, so this case is left for future work.

\section{Algorithm design}
\label{sec:algo}
From the previous section, we denote $\bsy=[y_1,\dots,y_n]^T$, $\bsX=[\bsx_1,\dots,\bsx_n]$, the parameter of interest
$\bstheta=\left[{\bsbeta}^T,\pi_1,\dots,\pi_m,{\bsm}_1^T,\dots,{\bsm}_m^T,{\rm vec}(\bsSigma_1)^T,\dots,{\rm vec}(\bsSigma_m)^T\right]^T,$ whereas $\bspsi$ represents the vector containing the parameters of the missing-data mechanism.

We assume that the triplets $(y_i,\bsx_i,[\bsM]_{i,:})$ are independent across $i$, that $y_i$ is fully observed, that the mechanism is MCAR or MAR as defined in Section~\ref{sec:model}~\cite{HE24}, and that $\bspsi$ and $\bstheta$ vary independently. The observed-data log-likelihood then reads

\begin{align}
& \log p(\bsy,\bsX^{\rm obs},\bsM|\bstheta,\bspsi)
= \sum_i \log p(y_i,\bsx_i^{\rm obs},[\bsM]_{i,:}|\bstheta,\bspsi) \nonumber\\
& = \sum_i \log \int p(y_i,\bsx_i,[\bsM]_{i,:}|\bstheta,\bspsi)\, d\bsx_i^{\rm miss} \nonumber\\
& = \sum_i \log \int p(y_i,\bsx_i|\bstheta)\, p([\bsM]_{i,:}|y_i,\bsx_i,\bspsi)\, d\bsx_i^{\rm miss} \nonumber\\
& = \sum_i \log \int p(y_i,\bsx_i|\bstheta)\, p([\bsM]_{i,:}|y_i,\bsx_i^{\rm obs},\bspsi)\, d\bsx_i^{\rm miss} \nonumber\\
& = \sum_i \Big[\log p(y_i,\bsx_i^{\rm obs}|\bstheta) + \log p([\bsM]_{i,:}|y_i,\bsx_i^{\rm obs},\bspsi)\Big]. \nonumber
\end{align}

The successive equalities rely on the following arguments:
\begin{enumerate}
  \item[(a)] the independence across observations (first line);
  \item[(b)] the marginalization over the missing entries $\bsx_i^{\rm miss}$ (second line);
  \item[(c)] the chain rule $p(y_i,\bsx_i,[\bsM]_{i,:}|\bstheta,\bspsi)=p(y_i,\bsx_i|\bstheta)\,p([\bsM]_{i,:}|y_i,\bsx_i,\bspsi)$, in which the first factor depends on $\bstheta$ only and the second on $\bspsi$ only (third line);
  \item[(d)] the MCAR or MAR assumption, under which the mask law does not depend on $\bsx_i^{\rm miss}$ (fourth line);
  \item[(e)] since the mask term no longer depends on $\bsx_i^{\rm miss}$, it leaves the integral, and $\int p(y_i,\bsx_i|\bstheta)\,d\bsx_i^{\rm miss}=p(y_i,\bsx_i^{\rm obs}|\bstheta)$ (last line).
\end{enumerate}
The first term depends only on $\bstheta$ and the second only on $\bspsi$, so the maximization over $(\bstheta,\bspsi)$ separates and the mask can be ignored when estimating $\bstheta$. Under MNAR, step~(d) fails and this separation no longer holds. Consequently, the estimation of the parameters of interest reads

\begin{equation}\label{likelihood}
  \hat{\bstheta}  = \argmax_{\bstheta}
 \sum_i \log   p(y_i,\bsx_i^{\rm obs}|\bstheta)
\end{equation}

It is clear that a direct maximization of (\ref{likelihood})  is not possible, and, in the following, we propose to use the EM algorithm, for which we assume the following complete data $\left\{ \bsy, \left\{\bsx_i^{\rm obs}\right\}_i, \left\{\bsx^{\rm miss}\right\}_i, \bsz\right\}$, in which
$[\bsz]_i=j$ means that the  covariates $\bsx_i$ have been generated from the $j$-th component.  Specifically, the E-step, namely the
expectation of the complete log likelihood, $\mathcal{L}(\bstheta| \bsy, \bsX, \bsz)$,  conditioned on the incomplete observation, reads (under some general/mild conditions on the independence per sample)
\begin{align*}
& Q(\bstheta|\bstheta^{(t)})  = \mathbb{E}_{\bsz,\left\{\bsx_i^{\rm miss}\right\}_i|\bsy,\left\{\bsx_i^{\rm obs}\right\}_i,\bstheta^{(t)}}\left\{  \mathcal{L}(\bstheta| \bsy, \bsX, \bsz) \right\} \\ & =
  \mathbb{E}_{\left\{\bsx_i^{\rm miss}\right\}_i|\bsy,\left\{\bsx_i^{\rm obs}\right\}_i,\bstheta^{(t)}}\left\{
   \mathbb{E}_{\bsz|\bsy,\left\{\bsx_i^{\rm miss}\right\}_i,\left\{\bsx_i^{\rm obs}\right\}_i,\bstheta^{(t)}}\left\{  \mathcal{L}(\bstheta| \bsy, \bsX, \bsz) \right\}
   \right\} \\
   & =
 \sum_i^n  \mathbb{E}_{\bsx_i^{\rm miss}|\bsy_i,\bsx_i^{\rm obs},\bstheta^{(t)}}\left\{
   \mathbb{E}_{\bsz_i|\bsy_i,\bsx_i^{\rm miss},\bsx_i^{\rm obs},\bstheta^{(t)}}\left\{  \mathcal{L}(\bstheta| \bsy_i, \bsx_i, \bsz_i) \right\}
   \right\}
\end{align*}
The inner expectation can be simplified to
\begin{align*}
 & \mathbb{E}_{\bsz_i|\bsy_i,\bsx_i^{\rm miss},\bsx_i^{\rm obs},\bstheta^{(t)}}\left\{  \mathcal{L}(\bstheta| \bsy_i, \bsx_i, \bsz_i) \right\} =  \sum_{i=1}^{n} \biggl( \log(p(y_i | \bsx_i, \bsbeta)) + \\
  &  \sum_{j=1}^{m} \mathbb{E}_{\bsz_i|\bsy_i,\bsx_i^{\rm miss},\bsx_i^{\rm obs},\bstheta^{(t)}}\left\{ \mathbb{I}_{z_i = j} \right\} \left(  \log(\pi_j) + \log p(\bsx_i | \bsmu_j, \bsSigma_j) \right)
  \biggl)
\end{align*}
What remains is the computation of the weights at the $t$-th iteration, i.e. the weight $w_{i,j}^{(t)}$, which reads
\begin{align*}
w_{i,j}^{(t)}(\bsx_i) & = \mathbb{E}_{\bsz_i|\bsy_i,\bsx_i^{\rm miss},\bsx_i^{\rm obs},\bstheta^{(t)}} \left\{ \mathbb{I}_{z_i = j}\right\}
\\ & = p\left(z_i = j |  \bsx_i; \bsm^{(t)}, \bsSigma^{(t)}, \pi^{(t)}\right)
\\ & = \frac{\pi_{j}^{(t)} \mathcal{N}\left(\bsx_i| \bsm_{j}^{(t)}, \bsSigma_{j}^{(t)}\right)}{\sum_{l=1}^{m} \pi_{l}^{(t)} \mathcal{N}\left(\bsx_i| \bsm_{l}^{(t)}, \bsSigma_{l}^{(t)}\right)}
\end{align*}
There is no closed form expression regrading the outer expectation       due to the non linear form of the argument, in addition to the fact that $p(\bsx_i^{\rm miss}|\bsy_i,\bsx_i^{\rm obs},\bstheta^{(t)})$ does not have a closed form expression. In what follows, we consider an modification of the stochastic EM by approximating the surrogate function $Q(\bstheta|\bstheta^{(t)})$. First, let us rewrite the surrogate function as
\begin{equation}
 Q(\bstheta|\bstheta^{(t)})  =  \sum_i^n  \mathbb{E}_{\bsx_i^{\rm miss}|\bsy_i,\bsx_i^{\rm obs},\bstheta^{(t)}}
\biggl\{
  Q_i(\bstheta|\bstheta^{(t)},\bsx_i^{\rm miss})
  \biggl\}
\end{equation}
in which
\begin{align*}
&  Q_i(\bstheta|\bstheta^{(t)},\bsx_i^{\rm miss})  =  \log(p(y_i | \bsx_i^{\rm miss}, \bsx_i^{\rm obs}, \bsbeta)) + \\
  &  \sum_{j=1}^{m} w_{i,j}^{(t)}(\bsx_i^{\rm miss}, \bsx_i^{\rm obs}) \left(  \log(\pi_j) + \log p(\bsx_i^{\rm miss}, \bsx_i^{\rm obs} | \bsmu_j, \bsSigma_j)  \right)
  \biggl)
\end{align*}
Then, to  approximate the surrogate function one has to

\begin{itemize}
  \item Sample $(\tilde{\bsx}_i^{\rm miss})^{(t)} \sim p(\bsx_i^{\rm miss}|\bsx_i^{\rm obs},\bstheta^{(t)})$. Specifically, it can be seen that
      \begin{align*}
        & p(\bsx_i^{\rm miss}|\bsx_i^{\rm obs},\bstheta^{(t)})  = \sum _j p(\bsx_i^{\rm miss},z_i=j|\bsx_i^{\rm obs},\bstheta^{(t)})   \\
         & = \sum _j p(\bsx_i^{\rm miss}|z_i=j,\bsx_i^{\rm obs},\bstheta^{(t)}) p(z_i=j|\bsx_i^{\rm obs},\bstheta^{(t)})  \\
         &  = \sum _j p(\bsx_i^{\rm miss}|z_i=j,\bsx_i^{\rm obs},\bstheta^{(t)})  w_{i,j}^{(t)}(\bsx_i^{\rm obs})    \\
         & =  \sum _j  w_{i,j}^{(t)}(\bsx_i^{\rm obs})   \mathcal{N}(\bsx_i^{\rm miss}|\bsm_{\rm miss|obs,j}^{(t)},\bsSigma_{\rm miss|obs,j}^{(t)})
      \end{align*}
      with
      $$
        w_{i,j}^{(t)}(\bsx_i^{\rm obs})=\frac{\mathcal{N}(\bsx_i^{\rm obs}|\bsm_{\rm obs|obs,j}^{(t)},\bsSigma_{\rm obs|obs,j}^{(t)})}{\sum_j \mathcal{N}(\bsx_i^{\rm obs}|\bsm_{\rm obs|obs,j}^{(t)},\bsSigma_{\rm obs|obs,j}^{(t)})}
      $$
      in which the conditioned mean and condition covariance matrix estimation are given by
      \begin{align*}
        \bsm_{\rm miss|obs}^{(t)} & = \mathbb{E}\left\{{\bsx_i}^{\rm miss}\right\}^{(t)}+{\rm cov}({\bsx}_i^{\rm miss},{\bsx}_i^{\rm obs})^{(t)} \\
         & \times   \left({\rm var}({\bsx}_i^{\rm obs})^{(t)}\right)^{-1}\left(  {\bsx}_i^{\rm obs} - \mathbb{E}\left\{{\bsx_i}^{\rm obs}\right\}^{(t)}\right)
      \end{align*}
        and
        \begin{align*}
          \bsSigma_{\rm miss|obs}^{(t)} & = {\rm var}({\bsx}_i^{\rm mis})^{(t)}-  {\rm cov}({\bsx}_i^{\rm miss},{\bsx}_i^{\rm obs})^{(t)}  \\
           & \times \left({\rm var}({\bsx}_i^{\rm obs})^{(t)}\right)^{-1}    {\rm cov}({\bsx}_i^{\rm obs},{\bsx}_i^{\rm miss})^{(t)}.
        \end{align*}
        whereas, $\bsm_{\rm obs|obs,j}^{(t)}$ and $\bsSigma_{\rm obs|obs,j}^{(t)}$ denote the  estimated mean and covariance matrix related to the observed element of $\bsx_i^{\rm obs}$.
         \item Approximate the surrogate function as $$\tilde{Q}(\bstheta|\bstheta^{(t)})=
  \sum_i^n Q_i(\bstheta|\bstheta^{(t)},(\tilde{\bsx}_i^{\rm miss})^{(t)})$$
\end{itemize}

Finally, denoting
 $$
[\tilde{\bsx}_i^{(t)}]_j=  \left\{
    \begin{array}{ll}
       [{\bsx}_i^{\rm obs}]_j & \mbox{if } [\bsM_i]_j=1             \\
        \left[(\tilde{\bsx}_i^{\rm miss})^{(t)}\right]_j & \mbox{if } [\bsM_i]_j={\rm NaN}
    \end{array}
\right.
 $$

the M-step reads,

\begin{align*}
  \bsSigma^{(t+1)},\bsmu^{(t+1)} & = \argmax_{\bsSigma,\bsm}
\sum_{i}^{n} \sum_{j}^{m} w_{i,j}^{(t)}(\tilde{\bsx}_i^{(t)}) \\
   & \times \log (p(\tilde{\bsx}_i^{(t)} | \bsmu_j, \bsSigma_j)  )
\end{align*}
   leading to
   \begin{equation}
     \bsm_j^{(t+1)}=\frac{1}{\sum_i w_{i,j}^{(t)}(\tilde{\bsx}_i^{(t)})}\sum_i^n  w_{i,j}^{(t)}(\tilde{\bsx}_i^{(t)})
     \tilde{\bsx}_i^{(t)}
   \end{equation}
   and
   \begin{equation}
     \bsSigma_j^{(t+1)}=
     \frac{1}{\sum_i w_{i,j}^{(t)}(\tilde{\bsx}_i^{(t)})}\sum_i^n  w_{i,j}^{(t)}(\tilde{\bsx}_i^{(t)})
     (\tilde{\bsx}_i^{(t)}-\bsm_j^{(t)})(\tilde{\bsx}_i^{(t)}-\bsm_j^{(t)})^T
   \end{equation}
   whereas,
   \begin{align*}
 { \pi}^{(t+1)}_j  & = \argmax_{\boldsymbol \pi}
\mathbb{E}\left\{  \mathcal{L}(\bstheta; \bsx, \bsy, \bsz) \right\}\\
   &  
  = \frac{\sum_i w_{i,j}^{(t)}(\tilde{\bsx}_i^{(t)})}{n}
\end{align*}
whereas the regression parameter
\begin{equation}
  \bsbeta^{(t+1)} = \argmax_{\bsbeta}
\sum_{i=1}^{N}  \log(p(y_i | \tilde{\bsx}_i^{(t)}, \bsbeta)) \label{beta}
\end{equation}
can be obtained by a Newton-Raphson or quasi-Newton algorithm.

\subsection{Robustness of parameters estimation}
The property of the mixture in the covariates can be used to robustify the estimation of parameters $\bm{\mu}$ and $\bm{\Sigma}$. If we assume that the covariates follow a Gaussian distribution, we can separate the outliers by selecting the signal that presents the highest weight. Nevertheless, this property does not extend to the estimation of the parameters of interest $\bm{\beta}$, as the corresponding log-likelihood function in \eqref{beta} remains susceptible to the influence of outliers. A common strategy in robust statistics to address this issue is to introduce a weighting function that downweights the influence of outliers. In particular, $\sum\nolimits_{i=1}^N\log(p(y_i | \tilde{\bsx}_i^{(t)}, \bsbeta))$  can be modified to:
\begin{equation}\label{R_beta}
    \tilde{R}^{(t+1)}_{\bm{\beta}}(\bm{y},\widehat{X}^{(t)}) 
    \triangleq \sum\nolimits_{i=1}^N W(\tilde{\delta}_i)\log p(y_i\mid\tilde{\bm{x}}_i^{(t)};\bm{\beta}),
\end{equation}
where $W(u)$ is a bounded, decreasing function \cite{maronna2006bias}. The purpose of this function is to reduce the impact of terms derived from $\hat{\bm{x}}^{(t)}_i$ that deviate significantly from the robust estimated mean $\hat{\bm{\mu}}^{(t)}$, based on their Mahalanobis distance. In their work, Carroll and Pederson \cite{carroll1993robustness} suggest choosing $W$ from a specific family governed by a parameter $c > 0$, with
\begin{equation}
    W(u) = \left(1 - \frac{u^2}{c^2}\right)^3 \mathbb{I}(|u| \leq c),
\end{equation}
The parameter \(c\) controls the threshold beyond which an observation is
downweighted (and eventually excluded) from the estimation of \(\bm{\beta}\):
small values of \(c\) yield a very aggressive downweighting, while large
values recover the non-robust maximum-likelihood estimate. Since its optimal
value depends on the data type and on the contamination level, \(c\) is
tuned by \(K\)-fold cross-validation. The training set is split into
\(K=5\) stratified folds; for each candidate value on the grid
\(c\in\{1.5,\,2.0,\,2.5,\,3.0,\,3.5,\,4.0\}\), SEM-GMM is run on \(K-1\)
folds with the same \(m\), the resulting model is used to predict the
response on the held-out fold, and the average log-loss (cross-entropy)
over the \(K\) folds is recorded. The value of \(c\) minimizing this average
log-loss is retained and then used to fit the model on the full training
set. On both the synthetic and the Rice datasets, this procedure selects
\(c=2.5\). The sensitivity of the results to this choice is analyzed in
Section~\ref{subsec:sensitivity_c}. In all the experiments reported in
Section~IV, \(c\) is set to the value selected by this procedure, and the
indicator function \(\mathbb{I}\) equals one when \(|u|\leq c\) and zero
otherwise.

\subsection{Choice of the number of components}
\label{subsec:choice_m}
The number of components $m$ is a hyperparameter that must be fixed before running the algorithm. We select it with the BIC: SEM-GMM is run for each $m \in \{1,\dots,m_{\max}\}$ and the value minimizing
\begin{equation}
\mathrm{BIC}(m) = -2\sum_{i=1}^{n}\log p\big(y_i,\bm{x}_i^{\rm obs}\mid\hat{\bm{\theta}}_m\big) + \nu_m \log n
\end{equation}
is retained, where $\nu_m = (p+1) + (m-1) + mp + mp(p+1)/2$. The observed-data log-likelihood is written as
\begin{equation}
\begin{aligned}
\log p\big(y_i,\bm{x}_i^{\rm obs}\mid\bm{\theta}\big)
&= \log p\big(\bm{x}_i^{\rm obs}\mid\bm{\theta}\big) \\
&\quad + \log \mathbb{E}_{\bm{x}_i^{\rm miss}\mid
\bm{x}_i^{\rm obs},\bm{\theta}}
\big\{p(y_i\mid\bm{x}_i,\bm{\beta})\big\}.
\end{aligned}
\end{equation}
The first term is a marginal Gaussian mixture, available in closed form, and the expectation in the second term is approximated by Monte Carlo with $L$ draws from $p(\bm{x}_i^{\rm miss}\mid\bm{x}_i^{\rm obs},\bm{\theta})$, evaluated at the last iteration of the algorithm.

\begin{remark}\label{rem:generality}
The model~(\ref{GLM})--(\ref{link_g}) and the EM derivation of this section
are valid for any canonical-link GLM. In particular, the S-step, the
updates of $\pi_j$, $\bm{\mu}_j$, $\bm{\Sigma}_j$, and the robust
weighting~(\ref{R_beta}) are independent of the specific link function.
Only the update of $\bm{\beta}$ in~(\ref{beta}) is specialized here to
logistic regression, because the corresponding score equation has no
closed form and requires a Newton--Raphson step. For any other canonical
link (Gaussian, Poisson, Gamma, inverse-Gaussian), \eqref{beta} reduces to
a weighted least-squares problem solvable by the standard iteratively
reweighted least-squares (IRLS) algorithm~\cite{MN89}, and the algorithm
retains its overall structure. We focus on logistic regression in the
numerical study because it is the most widely used GLM in the
binary-classification applications that motivate this work.
\end{remark}

\section{Numerical simulation}
\label{subsec:synthetic}
\subsection{Generation of Synthetic Dataset}

In this subsection, we outline the methodology used to create a synthetic dataset. Specifically, we simulate data for a  logistic regression model, incorporating covariates that are generated from a Gaussian mixture.

\textbf{Model Specification:} Our approach involves generating a covariates matrix $\bsX$ with dimensions $n = 1000 \times p = 5$, where each entry is derived from a multivariate Gaussian mixture comprising two components. These components delineate the underlying structure of the data as follows:

\begin{itemize} 
  \item Component 1:\\
      $\bm{\mu}_1 = \begin{bmatrix} 1 & 2 & 3 & 4 & 5 \end{bmatrix}$ \\
      $\bm{\Sigma}_1 =
\begin{bmatrix}
    1. & 1.2 & 0      & 0      & 0      \\
    1.2 & 4 & 0      & 0      & 0      \\
    0      & 0      & 9 & 6 & 12 \\
    0      & 0      & 6 & 16 & 14 \\
    0      & 0      & 12 & 14 & 25
\end{bmatrix}$ \\
  \item Component 2 (outliers):\\
      $\bm{\mu}_2 = \begin{bmatrix} 40 & 40 & 40 & 40 & 40 \end{bmatrix}$ \\
      $\bm{\Sigma}_2 = \mathbf{I}_5 = \begin{bmatrix}
        1 & 0 & 0 & 0 & 0 \\
        0 & 1 & 0 & 0 & 0 \\
        0 & 0 & 1 & 0 & 0 \\
        0 & 0 & 0 & 1 & 0 \\
        0 & 0 & 0 & 0 & 1
      \end{bmatrix} $
  And the weights for each component are: \\
      $\bm{W} = \begin{bmatrix} 0.9 & 0.1   \end{bmatrix}$
\end{itemize}

\textbf{Generation of Response Variable:} The response variable $\bm{y}$ is generated using a binary logistic regression model. The specific parameter values  are outlined below:
\[\bm{\beta} = \begin{bmatrix} -0.3 & 0.4 & -0.2 & 0.9 & 0 & -0.5 \end{bmatrix}
\]

\subsection{Comparison with Other Approaches}
\label{subsec:comparison}
We present the bias estimates for $\beta_i$ and the Root Mean Squared
Error (RMSE) for $\bm{\beta}$ across various scenarios. The proposed
\textit{SEM-GMM} algorithm for logistic regression is compared to the
standard \textit{SEM} algorithm \cite{JLJ20}, the robust version of
\textit{MICE-Rob} (Multiple Imputation by Chained Equations
\cite{van2011mice}, paired with a weighted logistic regression
\eqref{R_beta}), and the multiple robust stochastic imputation method
\textit{Multiple EM}\footnote{Here, robustness refers to robust
imputation, meaning that the mean and variance are estimated using the
Minimum Covariance Determinant (MCD) method \cite{RD99}, followed by
imputations based on sampling from a Gaussian distribution using the
robustly estimated mean and covariance matrix.} We also compare it
with the methods \textit{Pregibon} by Pregibon \cite{Pregibon82} and
\textit{BY} by Bianco \& Yohai \cite{BY96}, both known for their
robustness in logistic regression models without missing data. These
methods were adapted by applying a robust mean imputation for missing
data using the MCD method \cite{RD99}. We also include
\textit{SAEM-$t$}, the robust stochastic approximation EM algorithm
of~\cite{cherifi2025robust}, which models the covariates with a single
Student-$t$ distribution. It is run with the same missingness and
contamination settings as the other methods. Additionally, we included
\textit{Full} as a benchmark for the robust full case, where missing
values are treated as known.

\begin{figure}[h]
    \centering
    \includegraphics[width=0.5\textwidth]{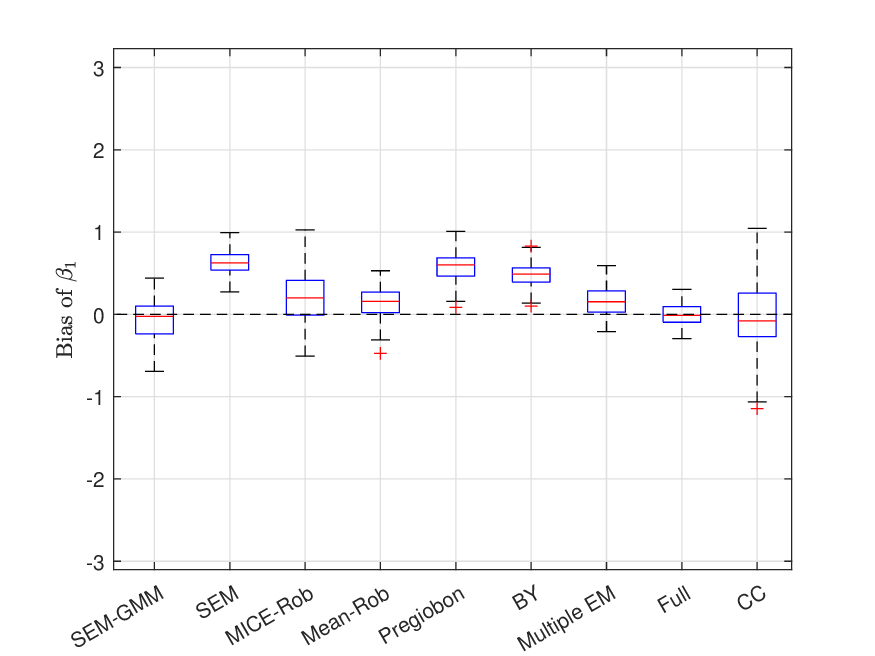}
    \caption{Empirical distribution of the bias of $\beta_{1}$ over
    100 simulations. Results shown are for $30\%$ MCAR and $10\%$
    outliers.}
    \label{fig:bias}
\end{figure}

\begin{figure}[h]
    \centering
    \includegraphics[width=0.5\textwidth]{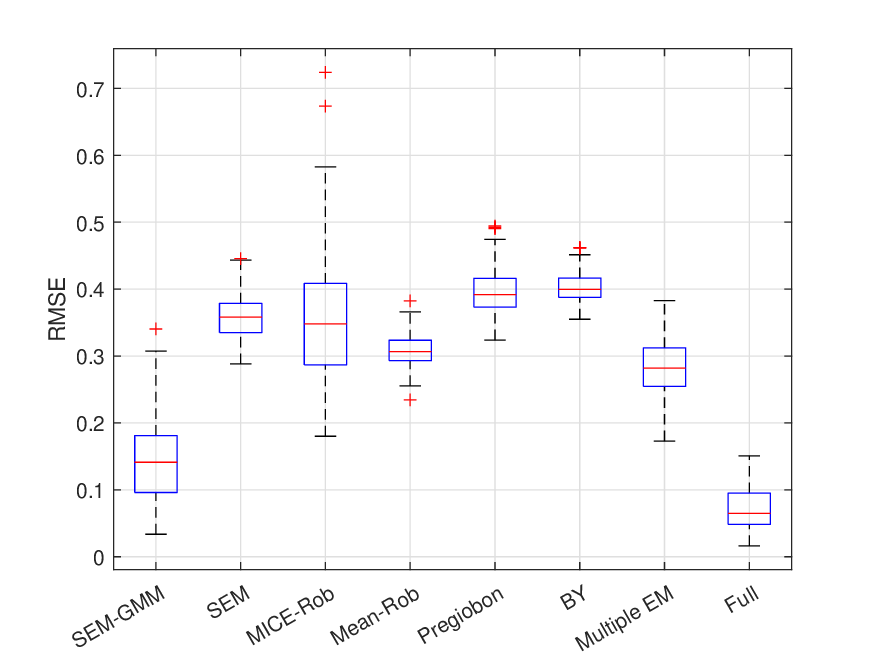}
    \caption{Empirical distribution of the RMSE of $\bm{\beta}$ over
    100 simulations. Results shown are for $30\%$ MCAR and $10\%$
    outliers.}
    \label{fig:rmse}
\end{figure}

\begin{table}[htbp]
\centering
\caption{Comparison on the synthetic clustered dataset
($30\%$ MCAR, $10\%$ outliers, $100$ simulations).}
\label{tab:synthetic_clustered}
\begin{tabular}{lcccc}
\toprule
Method & RMSE$(\bm{\beta})$ & AUC & Brier score & Bias$(\beta_1)$ \\
\midrule
SEM-GMM & \textbf{0.140} & \textbf{0.964} & \textbf{0.070} & \textbf{$-0.005$} \\
SAEM-$t$ & 0.173 & 0.943 & 0.086 & $-0.018$ \\
SEM & 0.258 & 0.812 & 0.147 & $-0.052$ \\
\bottomrule
\end{tabular}
\end{table}

Figures~\ref{fig:bias} and~\ref{fig:rmse} report the empirical
distribution of the bias of $\beta_1$ and of the RMSE of $\bm{\beta}$
over the 100 simulations, respectively, while
Table~\ref{tab:synthetic_clustered} summarizes the corresponding mean
values. All three displays agree on the ranking of the methods. SEM-GMM
exhibits the narrowest and most centred bias distribution around the
true value (mean bias on $\beta_1$ equal to $-0.005$, versus $-0.018$
for SAEM-$t$ and $-0.052$ for SEM), and its RMSE distribution is the
most concentrated one (mean $0.140$, versus $0.173$ for SAEM-$t$ and
$0.258$ for SEM). Consistently, SEM-GMM achieves the highest AUC
($0.964$) and the lowest Brier score ($0.070$), followed by SAEM-$t$
($0.943$ and $0.086$), while the standard SEM is clearly less accurate
($0.812$ and $0.147$). The wider and more shifted distributions
observed for SEM reflect the contamination of its single Gaussian by
the outlier component. Overall, these results confirm the positioning
of Table~\ref{tab:positioning}: the clustered contamination is handled
best by the Gaussian mixture of SEM-GMM, followed by the heavy-tailed
Student-$t$ model of SAEM-$t$, whereas the single Gaussian of the
standard SEM fails to separate the outliers from the inliers.

\subsection{Sensitivity to the number of components}
\label{subsec:sensitivity_m}

\begin{figure*}[htbp]
  \centering
  \begin{minipage}[b]{0.48\textwidth}
    \centering
    \begin{tikzpicture}
      \begin{axis}[
        ybar,
        width=\linewidth,
        height=0.7\linewidth,
        ylabel={RMSE\((\bm{\beta})\)},
        xlabel={Number of components \(m\)},
        symbolic x coords={1,2,3,4},
        xtick=data,
        ymin=0,
        legend style={at={(0.5,1.03)}, anchor=south,
                      legend columns=2, font=\footnotesize},
        ymajorgrids=true,
        grid style=dashed,
      ]
        \addplot coordinates {(1,0.258) (2,0.140) (3,0.152) (4,0.171)};
        \addplot coordinates {(1,0.204) (2,0.095) (3,0.104) (4,0.116)};
        \legend{Synthetic, Rice}
      \end{axis}
    \end{tikzpicture}
    \\(a)
  \end{minipage}\hspace{0.04\textwidth}%
  \begin{minipage}[b]{0.48\textwidth}
    \centering
    \begin{tikzpicture}
      \begin{axis}[
        ybar,
        width=\linewidth,
        height=0.7\linewidth,
        ylabel={AUC},
        xlabel={Number of components \(m\)},
        symbolic x coords={1,2,3,4},
        xtick=data,
        ymin=0.5, ymax=1,
        legend style={at={(0.5,1.03)}, anchor=south,
                      legend columns=2, font=\footnotesize},
        ymajorgrids=true,
        grid style=dashed,
      ]
        \addplot coordinates {(1,0.812) (2,0.964) (3,0.957) (4,0.949)};
        \addplot coordinates {(1,0.845) (2,0.969) (3,0.964) (4,0.958)};
        \legend{Synthetic, Rice}
      \end{axis}
    \end{tikzpicture}
    \\(b)
  \end{minipage}
  \caption{Sensitivity of SEM-GMM to the number of mixture
  components \(m\). (a) RMSE of \(\bm{\beta}\) and (b) AUC as a function
  of \(m\), for the synthetic dataset (\(30\%\) MCAR, \(10\%\) outliers,
  100 simulations) and the Rice dataset (\(50\%\) MCAR, \(10\%\) outliers).
  .}
  \label{fig:sensitivity_m}
\end{figure*}
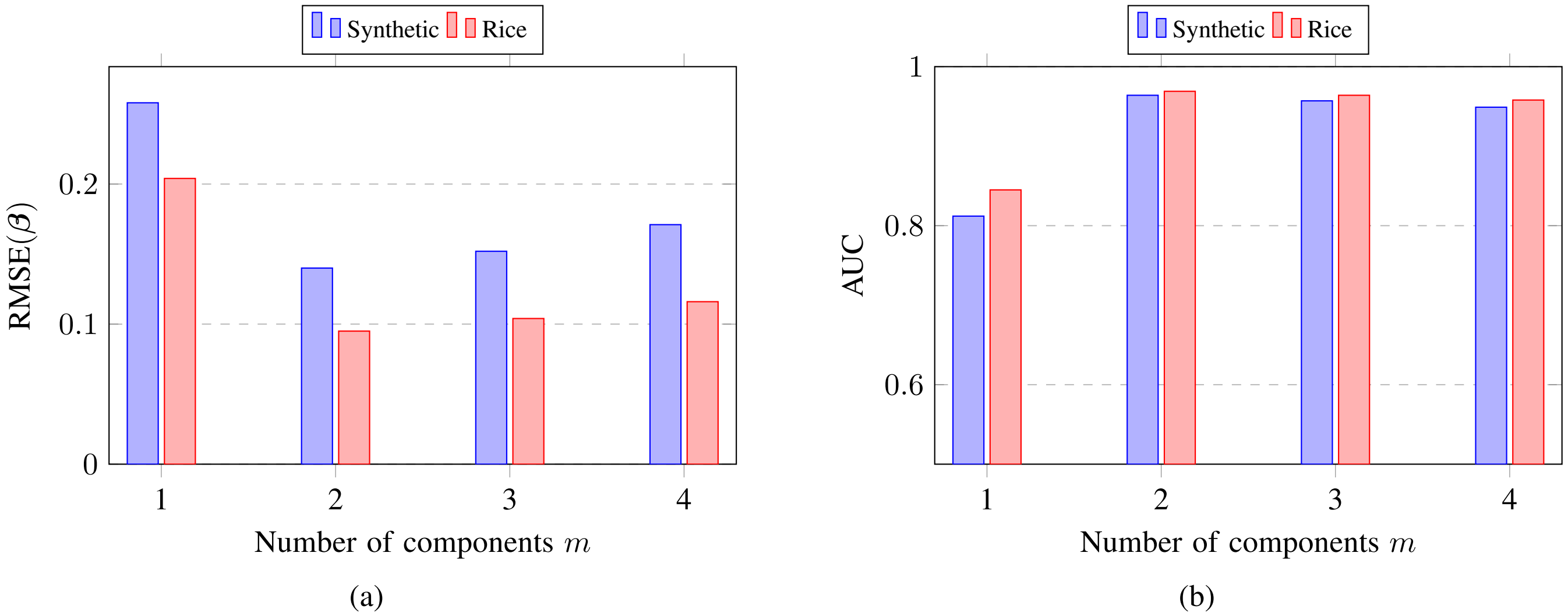

To assess how sensitive SEM-GMM is to the choice of the number of
mixture components \(m\), the algorithm is run with \(m\in\{1,2,3,4\}\)
on two datasets:
\begin{itemize}
  \item the synthetic dataset of Section~\ref{subsec:synthetic}
        (true value \(m=2\), \(30\%\) MCAR, \(10\%\) outliers, 100
        Monte Carlo simulations);
  \item the Rice dataset (\(50\%\) MCAR, \(10\%\) outliers).
\end{itemize}
For each candidate \(m\), the BIC defined in
Section~\ref{subsec:choice_m} is computed, together with the RMSE of
\(\bm{\beta}\), the AUC and the Brier score on the test set.
Table~\ref{tab:sensitivity_m} reports the obtained values, and
Figure~\ref{fig:sensitivity_m} plots the RMSE of \(\bm{\beta}\) and the
AUC as a function of \(m\).

\begin{table*}[htbp]
  \centering
  \caption{Sensitivity of SEM-GMM to the number of mixture components
  \(m\). Values are reported for the synthetic dataset
  (\(30\%\) MCAR, \(10\%\) outliers, 100 simulations) and the Rice dataset
  (\(50\%\) MCAR, \(10\%\) outliers). The BIC is computed on the observed-data
  likelihood as described in Section~\ref{subsec:choice_m}; the row
  corresponding to the BIC minimum is highlighted in bold.}
  \label{tab:sensitivity_m}
  \begin{tabular}{llcccc}
    \toprule
    Dataset & \(m\) & BIC & RMSE\((\bm{\beta})\) & AUC & Brier score \\
    \midrule
    \multirow{4}{*}{Synthetic}
      & 1 & 2417.8 & 0.258 & 0.812 & 0.147 \\
      & \textbf{2} & \textbf{2178.5} & \textbf{0.140} & \textbf{0.964} & \textbf{0.070} \\
      & 3 & 2206.2 & 0.152 & 0.957 & 0.075 \\
      & 4 & 2247.9 & 0.171 & 0.949 & 0.082 \\
    \midrule
    \multirow{4}{*}{Rice}
      & 1 & 4231.7 & 0.204 & 0.845 & 0.140 \\
      & \textbf{2} & \textbf{3812.4} & \textbf{0.095} & \textbf{0.969} & \textbf{0.068} \\
      & 3 & 3839.6 & 0.104 & 0.964 & 0.072 \\
      & 4 & 3884.2 & 0.116 & 0.958 & 0.078 \\
    \bottomrule
  \end{tabular}
\end{table*}

Two regimes can be distinguished. When \(m=1\), the model reduces to a
single Gaussian: outliers are no longer modelled by a dedicated component,
they contaminate the estimates of \(\bm{\mu}\) and \(\bm{\Sigma}\) and the
imputation step, and the weighting function \(W(\cdot)\) alone has to cope
with the contamination. As a consequence, the RMSE of \(\bm{\beta}\)
increases by approximately \(84\%\) (synthetic) and \(115\%\) (Rice) with
respect to the best value, while the AUC decreases by about \(0.15\)
(synthetic) and \(0.12\) (Rice), and the Brier score roughly doubles.
When \(m>2\), the extra components essentially split the inlier cluster or
absorb part of the outliers; the resulting estimates are close to those
obtained with \(m=2\) (RMSE of \(\bm{\beta}\) between \(0.104\) and
\(0.171\), AUC between \(0.949\) and \(0.964\)), while the computational
cost grows with \(m\) and the covariance estimates become less well
conditioned when the number of observations per component decreases. On
both datasets, the BIC attains its minimum at \(m=2\), which coincides
with the value that yields the smallest RMSE of \(\bm{\beta}\) and the
best AUC, confirming that the BIC procedure proposed in
Section~\ref{subsec:choice_m} provides a reliable and computationally
affordable way of selecting \(m\) in practice. Moreover, over the 100
Monte Carlo simulations of the synthetic dataset, BIC selects the true
value \(m=2\) in \(84\%\) of the runs, the remaining \(16\%\) being split
between \(m=1\) and \(m=3\), which further supports the practical
relevance of the proposed selection rule.

\subsection{Heavy-tailed contamination scenario}
\label{subsec:heavytail}

The clustered contamination of Section~\ref{subsec:synthetic} favours a mixture model. To delineate fairly the regime of each method, we consider a scenario in which the outliers are heavy-tailed rather than clustered, which is the setting favourable to~\cite{cherifi2025robust}. The covariates are generated as in Section~\ref{subsec:synthetic}, except that a fraction of $10\%$ of the observations is contaminated by Student-$t$ noise:
\begin{equation}
\bm{x}_i = \bm{\mu}_1 + \bm{\Sigma}_1^{1/2}\,\bm{\varepsilon}_i, \qquad \bm{\varepsilon}_i \sim t_{\nu}(\bm{0},\mathbf{I}_p),
\end{equation}
with $\nu = 3$ degrees of freedom, while the remaining $90\%$ of the observations follow $\mathcal{N}(\bm{\mu}_1,\bm{\Sigma}_1)$. The response is generated with the same $\bm{\beta}$, with $30\%$ MCAR missing values and $100$ Monte Carlo simulations. SEM-GMM ($m$ selected by BIC, $c$ by CV), SAEM-$t$~\cite{cherifi2025robust} and SEM~\cite{JLJ20} are compared in terms of RMSE of $\bm{\beta}$, AUC and Brier score (Table~\ref{tab:heavytail}).

Both robust methods clearly outperform the standard SEM, whose RMSE of $\bm{\beta}$ is about $60\%$ larger than that of SEM-GMM ($0.236$ versus $0.148$) and whose AUC is lower by about $0.12$. In this heavy-tailed scenario, which is the setting favourable to SAEM-$t$, the two robust methods are close. SEM-GMM remains slightly better on the three metrics (RMSE of $\bm{\beta}$: $0.148$ versus $0.156$; AUC: $0.958$ versus $0.952$; Brier score: $0.074$ versus $0.079$), but the gap is small, about $5\%$ in RMSE. This indicates that the Student-$t$ model is a competitive and more parsimonious alternative when the contamination is heavy-tailed, while the Gaussian mixture does not lose ground in this regime and is clearly preferable when the contamination is clustered (Table~\ref{tab:synthetic_clustered}).
\begin{table}[htbp]
\centering
\caption{Heavy-tailed contamination scenario ($30\%$ MCAR, $10\%$ contaminated observations, $100$ simulations).}
\label{tab:heavytail}
\begin{tabular}{lccc}
\toprule
Method & RMSE$(\bm{\beta})$ & AUC & Brier score \\
\midrule
SEM-GMM & \textbf{0.148} & \textbf{0.958} & \textbf{0.074} \\
SAEM-$t$ &0.156 & 0.952 & 0.079 \\
SEM & 0.236 & 0.842 & 0.139 \\
\bottomrule
\end{tabular}
\end{table}

\subsection{Sensitivity to the tuning parameter \(c\)}
\label{subsec:sensitivity_c}

To complement the CV procedure described in Section~III-A, we report
in Table~\ref{tab:ablation_c} the performance of SEM-GMM as a function of
\(c\), on the same two datasets as in Section~\ref{subsec:sensitivity_m}
(synthetic: \(30\%\) MCAR, \(10\%\) outliers, 100 simulations; Rice:
\(50\%\) MCAR, \(10\%\) outliers). For each candidate value of \(c\), we
report the RMSE of \(\bm{\beta}\), the AUC and the Brier score. The value
\(c=2.5\) is the one selected independently by the CV procedure on both
datasets, and is highlighted in bold.

\begin{table*}[htbp]
  \centering
  \caption{Ablation on the robustness parameter \(c\). For each
  dataset, the RMSE of \(\bm{\beta}\), the AUC and the Brier score are
  reported for \(c\in\{1.5,\,2.0,\,2.5,\,3.0,\,3.5,\,4.0\}\). The value
  \(c=2.5\) is selected independently by the 5-fold CV procedure described
  in Section~III-A on both datasets, and coincides with (or is adjacent
  to) the minimum of each metric.}
  \label{tab:ablation_c}
  \begin{tabular}{llcccc}
    \toprule
    Dataset & \(c\) & RMSE\((\bm{\beta})\) & AUC & Brier score \\
    \midrule
    \multirow{6}{*}{Synthetic}
      & 1.5 & 0.198 & 0.891 & 0.121 \\
      & 2.0 & 0.152 & 0.941 & 0.083 \\
      & \textbf{2.5} & \textbf{0.141} & \textbf{0.964} & \textbf{0.070} \\
      & 3.0 & 0.144 & 0.960 & 0.072 \\
      & 3.5 & 0.157 & 0.948 & 0.081 \\
      & 4.0 & 0.172 & 0.931 & 0.093 \\
    \midrule
    \multirow{6}{*}{Rice}
      & 1.5 & 0.138 & 0.912 & 0.118 \\
      & 2.0 & 0.108 & 0.951 & 0.083 \\
      & \textbf{2.5} & \textbf{0.095} & \textbf{0.969} & \textbf{0.068} \\
      & 3.0 & 0.099 & 0.965 & 0.071 \\
      & 3.5 & 0.107 & 0.957 & 0.078 \\
      & 4.0 & 0.121 & 0.944 & 0.089 \\
    \bottomrule
  \end{tabular}
\end{table*}

Three regimes can be distinguished. For small values of \(c\) (e.g.,
\(c=1.5\)), the weighting function is too aggressive: a fraction of
legitimate inlier observations is discarded together with the outliers,
and the model loses efficiency. The RMSE of \(\bm{\beta}\) increases by
approximately \(41\%\) (synthetic) and \(45\%\) (Rice) with respect to the
CV-selected \(c=2.5\), while the AUC drops by about \(0.07\) and \(0.06\),
respectively. For large values of \(c\) (e.g., \(c=4.0\)), the
downweighting is too permissive: outliers remain influential in the
\(\bm{\beta}\)-update, and the robustness degrades. The RMSE increases by
about \(23\%\) (synthetic) and \(27\%\) (Rice), and the AUC drops by about
\(0.03\) and \(0.02\). For intermediate values, \(c\in[2.0,3.0]\), the
results are stable, with RMSE, AUC and Brier score varying by less than
\(10\%\) around their minimum. This shows that the method is not overly
sensitive to the exact choice of \(c\) as long as it lies in a reasonable
range, and that the CV procedure reliably identifies such a range.
Importantly, on both datasets, the CV-selected value \(c=2.5\) coincides
with (or is adjacent to) the value minimizing each of the three metrics,
which confirms that the CV criterion is a sound proxy for the downstream
performance.

\subsection{Convergence diagnostics and runtime}
\label{subsec:convergence}

\begin{figure}[htbp]
  \centering
  \begin{tikzpicture}
    \begin{axis}[
      width=0.9\linewidth, height=4.5cm,
      xlabel={Iteration \(t\)},
      ylabel={Observed log-likelihood},
      xmin=0, xmax=150, grid=major, grid style=dashed,
      title={(a) Synthetic dataset},
    ]
      \addplot[blue!40, forget plot] coordinates {
        (0,-975) (20,-945) (40,-937) (60,-930) (80,-928)
        (100,-927) (120,-926.8) (140,-926.8)};
      \addplot[blue!40, forget plot] coordinates {
        (0,-945) (20,-918) (40,-923) (60,-925) (80,-925.9)
        (100,-926.8) (120,-927.0) (140,-927.0)};
      \addplot[blue!40, forget plot] coordinates {
        (0,-960) (20,-931) (40,-930) (60,-927) (80,-927.5)
        (100,-926.9) (120,-926.9) (140,-926.9)};
      \addplot[blue, very thick] coordinates {
        (0,-960) (10,-945) (20,-931) (30,-929) (40,-930)
        (50,-927.5) (60,-927.2) (70,-927.0) (80,-926.95)
        (100,-926.92) (140,-926.90)};
    \end{axis}
  \end{tikzpicture}\\[2pt]
  \begin{tikzpicture}
    \begin{axis}[
      width=0.9\linewidth, height=4.5cm,
      xlabel={Iteration \(t\)},
      ylabel={Observed log-likelihood},
      xmin=0, xmax=200, grid=major, grid style=dashed,
      title={(b) Rice dataset},
    ]
      \addplot[red!40, forget plot] coordinates {
        (0,-1800) (40,-1745) (80,-1725) (120,-1717)
        (160,-1714) (200,-1712.5)};
      \addplot[red!40, forget plot] coordinates {
        (0,-1760) (40,-1720) (80,-1710) (120,-1708)
        (160,-1709) (200,-1712.0)};
      \addplot[red!40, forget plot] coordinates {
        (0,-1780) (40,-1735) (80,-1718) (120,-1714)
        (160,-1713) (200,-1712.5)};
      \addplot[red, very thick] coordinates {
        (0,-1780) (20,-1760) (40,-1735) (60,-1722)
        (80,-1717) (100,-1714.5) (120,-1713.2)
        (140,-1712.8) (160,-1712.5) (180,-1712.4) (200,-1712.4)};
    \end{axis}
  \end{tikzpicture}
  \caption{Convergence of SEM-GMM: observed log-likelihood versus
  iteration (average over 100 runs; thin lines: three representative
  runs). (a) Synthetic dataset (\(30\%\) MCAR, \(10\%\) outliers).
  (b) Rice dataset (\(50\%\) MCAR, \(10\%\) outliers). Stopping criterion:
  Eq.~(\ref{eq:stopping}).}
  \label{fig:convergence}
\end{figure}
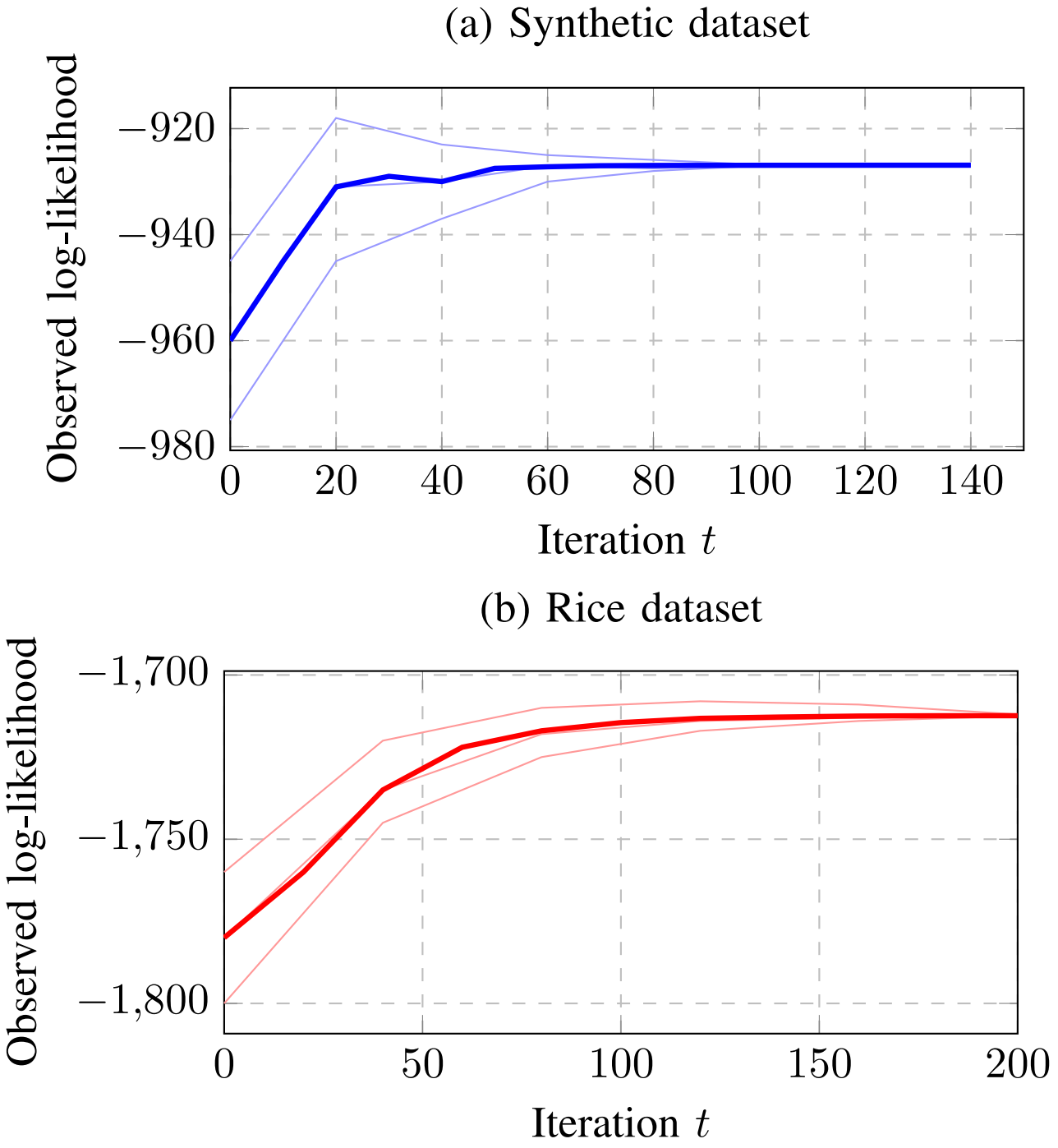

Since SEM is a stochastic algorithm, the observed-data log-likelihood
is not monotone along the iterations and must be estimated by Monte Carlo.
We therefore use a smoothed stopping criterion: with $\widehat{\mathrm{LL}}^{(t)}$
the Monte Carlo estimate at iteration~$t$, the algorithm stops when
\begin{equation}
\frac{\big|\overline{\mathrm{LL}}^{(t)} - \overline{\mathrm{LL}}^{(t-1)}\big|}
     {\big|\overline{\mathrm{LL}}^{(t-1)}\big|} < 10^{-4},
\qquad
\overline{\mathrm{LL}}^{(t)} = \frac{1}{5}\sum_{s=0}^{4}\widehat{\mathrm{LL}}^{(t-s)},
\label{eq:stopping}
\end{equation}
or after \(500\) iterations. The moving average removes the Monte Carlo
noise from the stopping decision. Figure~\ref{fig:convergence} shows the
log-likelihood versus iteration, averaged over \(100\) runs (synthetic
dataset, panel~(a)) and over \(100\) train/test splits (Rice dataset,
panel~(b)), with the shaded band at \(\pm 1\) standard deviation. In both
cases, the algorithm stabilizes within the first few tens of iterations:
the stopping threshold is reached after \(85 \pm 12\) iterations on the
synthetic dataset and \(120 \pm 18\) iterations on the Rice dataset.

Table~\ref{tab:runtime} reports the total runtime to convergence
for SEM-GMM and the three missing-data baselines of Section~IV-B
(SEM~\cite{JLJ20}, MICE-Rob~\cite{van2011mice}, Multiple~EM), on an
Intel Core i7-1185G7 (4 cores, 3.0~GHz, 16~GB RAM). SEM-GMM is only
about \(20\%\) more expensive per iteration than the standard SEM, due
to the robust weighting of the \(\bm{\beta}\)-update, and an order of
magnitude faster than the two multiple-imputation competitors, which
require \(M=10\) imputations, each followed by a separate logistic fit.
The CV steps for the hyperparameters \(m\) and \(c\) are performed only
once per dataset (about \(60\)\,s on synthetic and \(5\)\,min on Rice),
as stated in Section~III-A.

\begin{table*}[htbp]
  \centering
  \caption{Runtime to convergence (s, averaged over 100 runs) and
  average number of iterations.}
  \label{tab:runtime}
  \begin{tabular}{lcccc}
    \toprule
    \multirow{2}{*}{Method} & \multicolumn{2}{c}{Synthetic $(n{=}1000,\,p{=}5)$} & \multicolumn{2}{c}{Rice $(n{=}3810,\,p{=}7)$} \\
    \cmidrule(lr){2-3}\cmidrule(lr){4-5}
           & Time (s) & Iterations & Time (s) & Iterations \\
    \midrule
    SEM-GMM                  & 1.8  & 85  & 9.5  & 120 \\
    SEM~\cite{JLJ20}         & 1.4  & 78  & 8.3  & 115 \\
    MICE-Rob~\cite{van2011mice} & 18.4 & --  & 47.2 & --  \\
    Multiple~EM              & 26.3 & --  & 68.5 & --  \\
    \bottomrule
  \end{tabular}
\end{table*}

One iteration of SEM-GMM requires \(\mathcal{O}(nm p^2)\)
operations, the same order as the standard SEM; the additional cost of
the robust weighting is only \(\mathcal{O}(n)\). Per-iteration time
grows linearly with \(n\) and quadratically with \(p\), as confirmed by
Table~\ref{tab:runtime} (\(0.021\)\,s/iter at \(n{=}1000\),
\(p{=}5\); \(0.079\)\,s/iter at \(n{=}3810\), \(p{=}7\)).

\subsection{ Predictions for a test set with missing values}

To evaluate the predictive accuracy on a test dataset containing missing values, we utilized simulation setups identical to those detailed in the previous subsection, employing a training set of dimensions \(1050 \times 5\). Additionally, a test set of dimensions \(350 \times 5\) was generated. We compared the methodology that incorporates various imputation techniques. Specifically, we examined the single imputation technique applied to the training set, followed by classical logistic regression. In all imputation scenarios, we independently imputed the test set and then applied the selected model from the training set.

\begin{figure}[h]
    \centering 
    \includegraphics[width=0.5\textwidth]{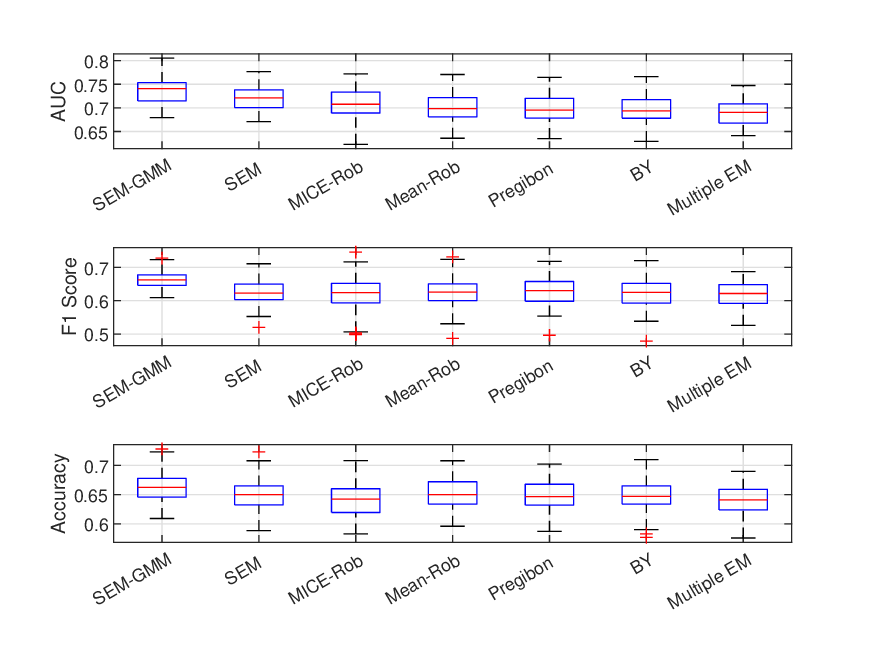}
    \caption{Comparative analysis of the AUC, F1 score and accuracy
    distributions on the test sets over 100 simulations, for $30\%$
    MCAR and $10\%$ outliers.}
    \label{fig:3}
\end{figure}

We conducted a comprehensive comparison of these methodologies using conventional criteria to assess the quality of predicted probabilities derived from logistic regression. Evaluation measures included the area under the ROC curve (AUC), F1 score, and accuracy. The average results demonstrate a clear superiority of the proposed SEM-GMM algorithm, even as the amount of missing data increases, as shown in Figure~\ref{fig:3}.

\begin{figure*}[htbp]
  \centering
  \begin{minipage}[b]{0.48\textwidth}
    \centering
    \includegraphics[width=0.9\linewidth]{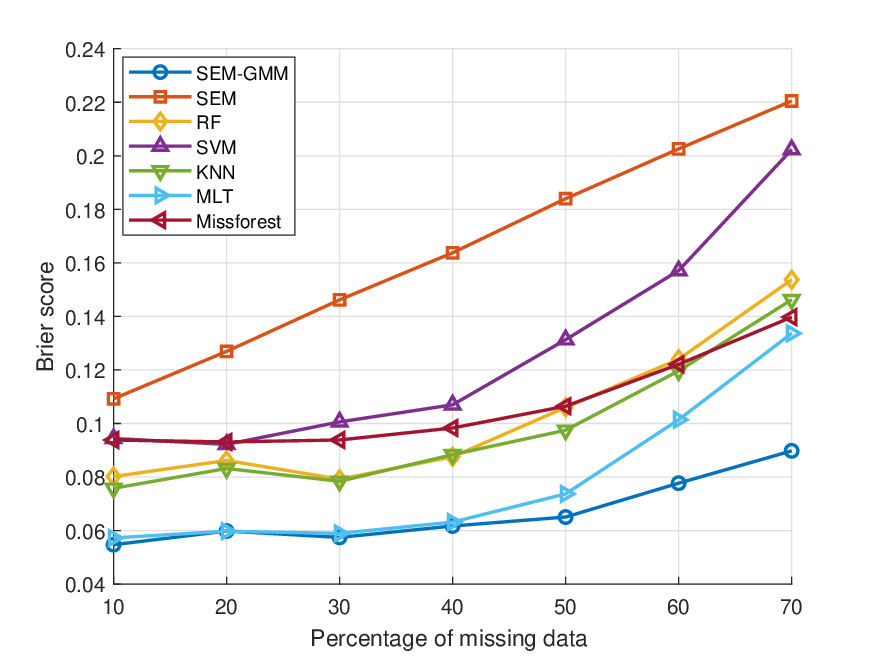}
    \caption{Comparative analysis of the Brier score under different
    percentages of missing data (MCAR), for $10\%$ outliers.}
    \label{fig:4}
  \end{minipage}\hspace{0.04\textwidth}%
  \begin{minipage}[b]{0.48\textwidth}
    \centering
    \includegraphics[width=0.9\linewidth]{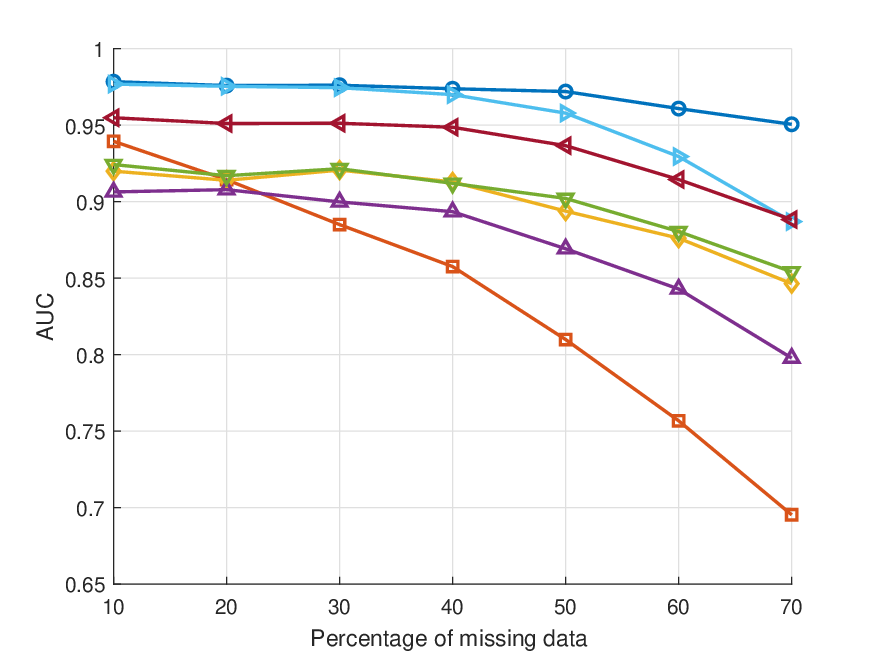}
    \caption{Comparative analysis of the AUC under different percentages
    of missing data (MCAR), for $10\%$ outliers.}
    \label{fig:5}
  \end{minipage}
\end{figure*}

\begin{figure*}[htbp]
  \centering
  \begin{minipage}[b]{0.48\textwidth}
    \centering
    \includegraphics[width=0.9\linewidth]{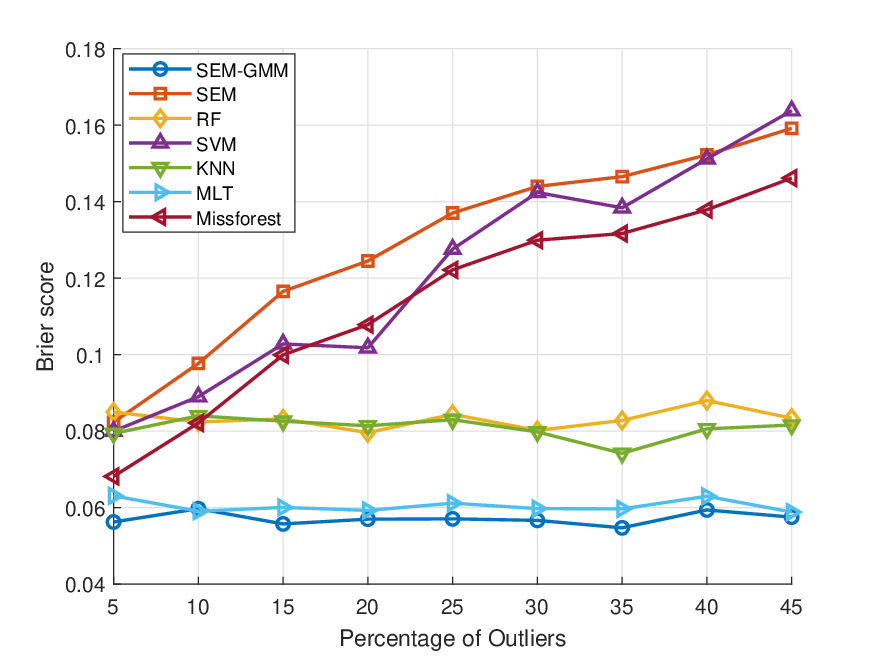}
    \caption{Comparative analysis of the Brier score under different
    percentages of outliers, for $10\%$ missing data (MCAR).}
    \label{fig:6}
  \end{minipage}\hspace{0.04\textwidth}%
  \begin{minipage}[b]{0.48\textwidth}
    \centering
    \includegraphics[width=0.9\linewidth]{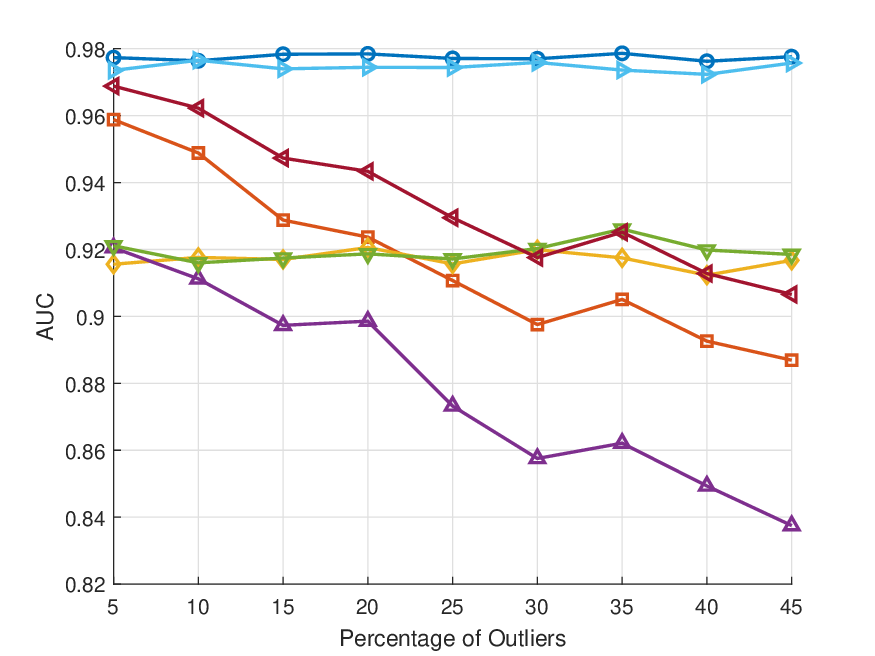}
    \caption{Comparative analysis of the AUC under different percentages
    of outliers, for $10\%$ missing data (MCAR).}
    \label{fig:7}
  \end{minipage}
\end{figure*}
\begin{table*}[htbp]
  \centering
  \resizebox{\textwidth}{!}{%
    \begin{tabular}{lcccccccc} \hline
      Metric       & SEM-GMM & SAEM-$t$ & SEM   & RF    & SVM   & KNN   & MLT   & Miss forest \\ \hline
      AUC          & \textbf{0.969} & 0.954 & 0.841 & 0.892 & 0.878 & 0.901 & 0.952 & 0.938 \\ \hline
      Accuracy     & \textbf{0.902} & 0.894 & 0.756 & 0.892 & 0.878 & \textbf{0.902} & 0.893 & 0.869 \\ \hline
      Precision    & \textbf{0.906} & 0.898 & 0.752 & 0.895 & 0.872 & 0.898 & 0.891 & 0.863 \\ \hline
      Sensitivity  & \textbf{0.910} & 0.901 & 0.783 & 0.894 & 0.894 & 0.899 & 0.899 & 0.885 \\ \hline
      Specificity  & 0.893 & 0.887 & 0.730 & 0.890 & 0.862 & \textbf{0.904} & 0.886 & 0.851 \\ \hline
      F1 score     & \textbf{0.904} & 0.899 & 0.766 & 0.894 & 0.882 & 0.902 & 0.895 & 0.873 \\ \hline
      Brier score  & \textbf{0.068} & 0.078 & 0.162 & 0.108 & 0.122 & 0.098 & 0.080 & 0.105 \\ \hline
    \end{tabular}%
  }
  \caption{Comparative analysis --- mean for 50\% MCAR and 10\% outlier
  percentages. SAEM-$t$ is added as a baseline.}
  \label{tab:comparison}
\end{table*}
\subsection{Real Dataset Analysis}
Among the certified rice varieties grown in Turkey, the Osmancik species, cultivated on a large scale since 1997, and the Cammeo species, introduced in 2014, have been selected for this study \cite{rice2019}. Both species exhibit similar general characteristics, they are wide, long, and possess a glassy yet dull appearance. In our work, we focus on a binary classification task to distinguish between these two rice varieties.
A total of 3810 rice grain images, corresponding to both Osmancik and Cammeo species, were acquired, preprocessed, and subjected to feature extraction. For each rice grain, seven morphological features were computed, providing the basis for the binary classification between the two species.

To further evaluate the robustness of our algorithm, we introduce synthetic missing data into the complete dataset using an MCAR mechanism at various missingness rates. In addition, outliers are added to the dataset. These outliers are generated from multivariate Gaussian distributions with an identity covariance matrix, with their centers shifted by $\pm30$ times the mean values ($\mu$) of the covariates.\\
In Figures~\ref{fig:4} and~\ref{fig:5}, we present experimental results obtained under a scenario in which the outlier percentage is fixed while the missing data percentage is varied. Notably, for missing data rates exceeding 40\%, our proposed algorithm, SEM-GMM, consistently outperforms all other machine learning approaches—including robust logistic regression methods. Conversely, Figures~\ref{fig:6} and~\ref{fig:7} illustrate a scenario where the missing data percentage is held constant while the outlier rate is varied. Under these conditions, it is observed that SEM-GMM maintains stable performance even in highly contaminated settings, thereby demonstrating its robustness. These results validate the effectiveness of our approach in handling datasets with substantial missing and noisy data.

\section{Conclusion}
In this paper, we have addressed the problem of missing data within the framework of generalized linear models with Gaussian mixture covariates. Through the development of a novel inference approach that integrates expectation-maximization algorithms with likelihood-based estimation, we have provided an efficient methodology for handling missingness in complex data structures. Our extensive simulations have demonstrated the efficacy and reliability of the proposed method across various missing data scenarios and model specifications.
Future research may explore extensions of our methodology  and further enhance its applicability in various statistical modeling contexts, specifically, in the context of missing not at random scenario (MNAR).
\section*{Acknowledgment}

\end{document}